\documentclass[lettersize,journal]{IEEEtran}
\usepackage{amsmath,amsfonts}
\usepackage{algorithmic}
\usepackage{array}
\usepackage{hyperref}
\usepackage{caption}
\usepackage{subfig}
\usepackage{textcomp}
\usepackage{stfloats}
\usepackage{url}
\usepackage{verbatim}
\usepackage{makecell}
\usepackage{graphicx}
\usepackage{hyperref}
\usepackage{array}
\usepackage{multirow}
\usepackage{amsmath}
\usepackage{amsthm}
\usepackage{amssymb}
\usepackage{etoolbox}
\usepackage{algorithmic}
\usepackage{algorithm}
\usepackage{booktabs} 
\usepackage{graphicx}
\usepackage{multirow}
\usepackage{array} 
\usepackage{xspace}
\usepackage{newtxtext,newtxmath}
\usepackage{balance}
\usepackage{cite}

\newtheorem{myPro}{Proposition}
\newtheorem{myAssu}{Assumption}
\newtheorem{theorem}{Theorem}

\begin{document}
	\title{Joint Token Reduction and Resource Allocation for Collaborative Vision Transformer Inference over Wireless Edge Networks}
	\author{Luyan~Xu, Xianke~Qiang, Zheng~Chang,~\IEEEmembership{Senior~Member,~IEEE}, Geyong Min,~\IEEEmembership{Senior~Member,~IEEE}
    
\thanks{L. Xu, X. Qiang and Z. Chang are with the School of Computer Science and Engineering, University of Electronic Science and Technology of China, Chengdu 611731, China. G. Min is with Department of Computer Science, University of Exeter, Exeter, U.K.}

}

\maketitle
\begin{abstract}
    Although Vision Transformers (ViTs) have achieved remarkable performance in visual understanding tasks, the associated high computational and communication costs hinder efficient deployment in edge intelligence environments. Device-edge collaborative inference offers a promising approach by distributing model execution between edge devices and servers. This paper investigates distortion-aware device-edge collaborative ViT inference with token reduction. The device retains informative tokens based on attention scores at the split point and transmits them to the server to complete inference. We first establish an upper bound on output logits distortion in terms of token reconstruction distortion at the split layer under a local stability condition. We then derive a retention-dependent distortion bound under a calibrated reconstruction-error scaling assumption, characterizing how token retention and model partitioning affect inference distortion. Based on this analysis, we formulate a distortion-bound minimization problem that jointly optimizes the token retention ratio, split point, transmit power, and computation frequencies subject to latency requirements, energy budgets, and resource limits. We further develop an efficient algorithm to address the resulting mixed-integer nonconvex problem. Finally, evaluations on CIFAR-100 and ImageNet-1K show that the analytical model captures the observed distortion trends across token retention ratios and split points. The proposed joint design achieves higher classification accuracy than the evaluated benchmark schemes under the evaluated latency and energy constraints.
\end{abstract}


\section{Introduction}\label{sec:introduction}

Transformer-based vision models have significantly advanced visual representation learning, becoming important backbones in modern computer vision~\cite{9716741,10834497}. By representing images as sequences of visual tokens and capturing long-range dependencies through self-attention, Vision Transformers (ViTs) and their variants~\cite{vit,swin,detr} support a range of edge applications, including augmented reality~\cite{aria}, autonomous driving~\cite{hawkdrive}, and UAV-based visual tracking~\cite{uav_tracking}.  These applications demand both accurate predictions and low inference latency. Meeting these demands with limited communication and computation resources therefore remains a major challenge for deploying vision models at the network edge.

Existing inference paradigms face different limitations. On-device inference avoids input transmission but faces a substantial computation burden on resource-constrained edge devices~\cite{efficient_vit_survey}. For example, the average per-image inference latency of ViT-B with a $224 \times 224$ input is 78.63~ms on a Jetson Orin Nano GPU, compared with only 3.88~ms on a Tesla V100 GPU~\cite{jiang2025janus}. Alternatively, on-server inference exploits more powerful computing resources by offloading the entire inference task to a server. However, transmitting raw inputs over wireless links incurs potential privacy risks\cite{10542529}. To overcome these challenges, collaborative inference has emerged as a promising approach, where an edge device and a server jointly execute model inference~\cite{split_computing_survey,11684892}. Specifically, the model is partitioned into on-device and on-server sub-models. The device extracts intermediate representations through the initial layers and transmits them to the server for subsequent processing, thereby reducing the device-side computation burden and avoiding direct transmission of raw inputs.

However, the transmission of intermediate representations can incur substantial communication overhead in collaborative inference. For a standard ViT, the token count and embedding dimension remain unchanged across Transformer layers. Adjusting the split point therefore redistributes computation between the device and server without reducing the transmission payload~\cite{vit,jiang2025janus}. To alleviate this bottleneck, token pruning and merging can be applied at the split point to shorten the intermediate sequence by removing redundant tokens or aggregating them into compact representations~\cite{dynamicvit,tome}. This reduces both the communication overhead and subsequent server-side computation~\cite{jiang2025janus}.

These efficiency gains, however, come at the potential cost of inference quality. Aggressive token reduction may discard task-relevant information, while retaining too many tokens may violate latency or energy constraints\cite{qiang2026semantic}. Determining an appropriate retention ratio thus requires characterizing its impact on inference distortion, which is challenging due to the propagation of representation changes through subsequent nonlinear attention and feed-forward layers. Moreover, the retention ratio is closely coupled with the split point and resource allocation\cite{10714368}. The split point determines the computation workload at each side and the number of layers that benefit from token reduction, while transmit power and computation frequencies affect execution latency and energy consumption. These interactions call for a joint design of token retention, model splitting, and communication and computation resources, guided by an analysis of inference distortion.

Motivated by these challenges, we propose a distortion-aware framework for collaborative ViT inference. The framework retains important tokens and aggregates the remaining ones at the split point to reduce transmission and server-side computation overhead. We analyze the inference distortion introduced by token reduction and use the resulting model to guide the joint design of token retention, model splitting, and resource allocation under latency and energy constraints. The main contributions are summarized as follows:

\begin{itemize}
    \item We propose a collaborative ViT inference architecture that partitions the model between the device and edge server and performs token reduction at the split point. The proposed design retains task-relevant tokens while aggregating the remaining tokens before transmission, thereby reducing both communication overhead and subsequent server-side computation.
    
    \item Under local Lipschitz stability conditions, we bound the output-logit distortion in terms of the token reconstruction distortion at the split point. Inspired by high-resolution quantization theory, we further develop a retention-dependent distortion model that captures the effects of the token retention ratio and representation complexity.

    \item We formulate a joint optimization problem over the split point, token retention ratio, transmit power, and device/server computation frequencies under latency and energy constraints. To solve it efficiently, we develop an algorithm combining split-point enumeration, retention-ratio search, and convex resource allocation.

    \item We experimentally validate the proposed distortion model across multiple datasets and evaluate the joint design against benchmark schemes in terms of inference quality, latency, and energy consumption under different resource conditions.
\end{itemize}

The remainder of this paper is organized as follows. Section~\ref{sec:related_work} discusses the research motivations and related work. Section~\ref{sec:system_model} introduces the proposed architecture and system model. Section~\ref{sec:distortion_bound} analyzes the inference distortion induced by token reduction and establishes an upper bound. Section~\ref{sec:optimization} formulates the joint optimization problem and develops an efficient solution algorithm. Section~\ref{sec:experiments} presents experimental results to evaluate the distortion model and the proposed joint design. Section~\ref{sec:conclusion} concludes the paper.

\section{Related Works}
\label{sec:related_work}

    Collaborative inference improves execution efficiency through model partitioning and resource allocation~\cite{split_computing_survey}. Recent studies have coupled these decisions with hardware and workload adaptation. DVFO jointly adjusts device operating frequencies and feature-map offloading through deep reinforcement learning~\cite{dvfo}, while FIN combines early-exit DNNs with model partitioning, placement, and resource allocation across mobile, edge, and cloud nodes~\cite{fin}. Katare et al. develop an energy-aware partitioning approach for vision workloads that accounts for heterogeneous device capabilities and communication costs~\cite{energy_aware_partition}. Beyond execution configuration, Lyu et al. incorporate model pruning into collaborative inference and use distortion analysis to guide the joint optimization of pruning, splitting, and communication and computation resources~\cite{lyu2026larger}.
    
    For ViTs, token reduction offers a complementary approach to efficient inference by reducing the workload itself. DynamicViT prunes tokens according to input-dependent importance~\cite{dynamicvit}, whereas ToMe merges similar tokens through lightweight matching~\cite{tome}. Building on these approaches, ToFu combines pruning and merging while addressing feature norm changes introduced by aggregation~\cite{tofu}. DTEM and LTM further introduce learnable components to improve merging decisions and construct compact token representations~\cite{dtem,ltm}. These methods primarily improve the accuracy--efficiency trade-off within the model; applying token reduction to collaborative inference also requires considering its effect on intermediate data transmission.
    
    Intermediate representation compression connects model efficiency with communication overhead. FrankenSplit generates compact features through shallow variational bottlenecks~\cite{frankensplit}, while CO-PILOT incorporates controlled lossy mechanisms into model partitioning to reduce latency while preserving accuracy~\cite{copilot}. Janus extends this direction to collaborative ViT inference by jointly selecting the token compression level and split point using latency predictions and bandwidth estimates~\cite{jiang2025janus}. This adapts compression and execution to network conditions, but its joint decisions do not include transmit power or device and server computation frequencies under energy constraints. Its treatment of compression-induced quality loss also relies on empirical evaluation rather than an explicit output distortion model.
    
    Existing studies thus provide mechanisms for resource-efficient execution and representation reduction, but their integration requires further consideration of inference quality. In collaborative ViT inference, token retention affects prediction quality, transmission volume, and server-side computation simultaneously. Its configuration therefore needs to account for both model splitting and resource allocation under latency and energy constraints. Motivated by this need, we propose a distortion-aware framework that combines important-token retention with aggregation of the remaining tokens and uses the resulting distortion model to guide their joint design.

\section{Architecture and System Model}
\label{sec:system_model}
    \subsection{System Overview}
\begin{figure*}[t]
            \centering
            \includegraphics[width=\textwidth]{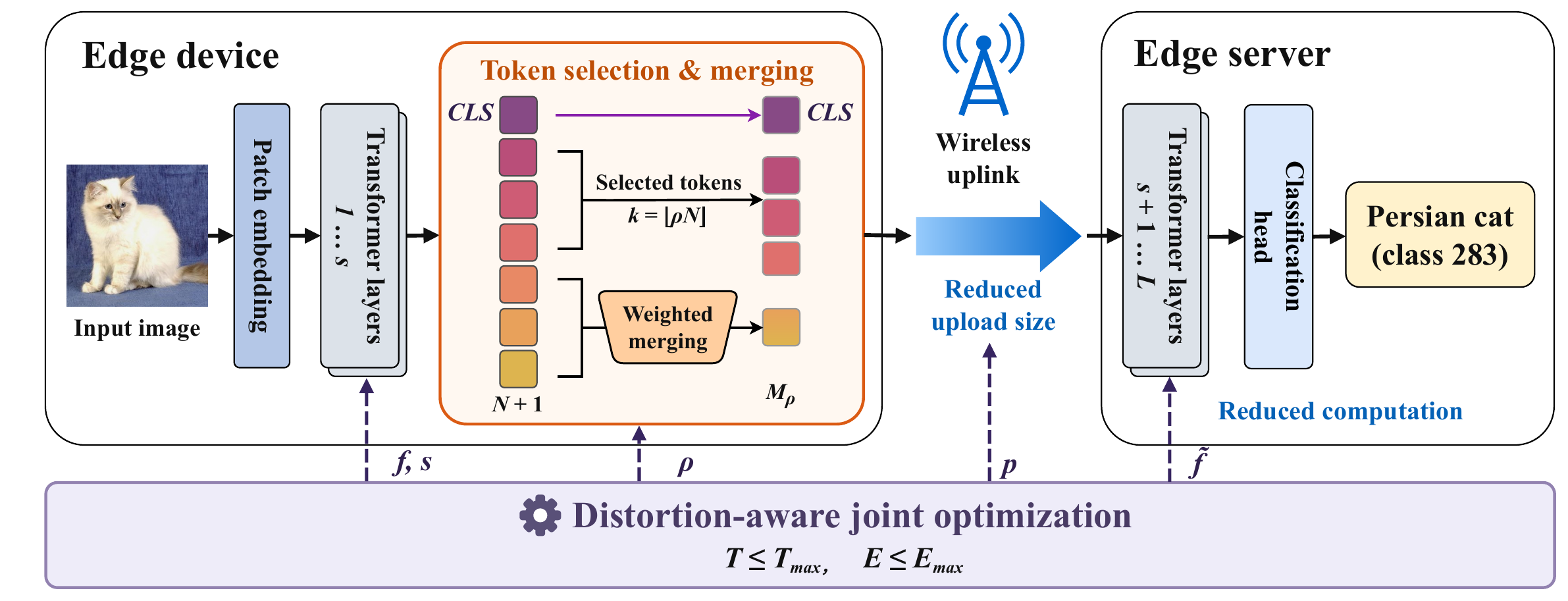}
            \caption{Overview of the proposed collaborative ViT inference system.}
            \label{fig:system_overview}
        \end{figure*}

        As illustrated in Fig.~\ref{fig:system_overview}, we consider a wireless collaborative ViT inference system consisting of an edge device and an edge server. A pre-trained ViT with $L$ Transformer layers is partitioned at split point $s$. The edge device executes the first $s$ layers, reduces the resulting token sequence as detailed in Section~\ref{subsec:on_device_inference}, and transmits the reduced sequence to the edge server over a wireless link. The server then executes the remaining $L-s$ layers and the classification head to obtain the final prediction. In our system, the split point, token retention ratio, and communication and computation resource allocation are adaptively determined based on network conditions to satisfy the latency and total energy constraints.

    \subsection{Token Reduction Model} \label{subsec:on_device_inference}
        Let $\phi$ denote the input image. After patch embedding, the image is converted into $N$ image tokens, and a \texttt{[CLS]} token is prepended for classification. Thus, the original token number is $M_0=N+1$. After the first $s$ Transformer layers, the split-layer token sequence is $X_s=[x_0,x_1,\ldots,x_N]$, where $x_0$ is the \texttt{[CLS]} token, $x_i$ is the $i$-th image token, and each token has embedding dimension $d_e$.

        In self-attention, tokens contribute differently to the final classification output, and the attention scores reflect their relative importance\cite{qiang2026semantic,vit}. The attention matrix is computed as
            \begin{equation}
                A=\operatorname{softmax}\left(\frac{QK^T}{\sqrt d}\right),
                \label{eq:self_attention_score}
            \end{equation}
        where $Q$ and $K$ are the query and key matrices of all tokens, and $d$ is the key dimension. The attention score of image token $x_i$ relative to the \texttt{[CLS]} token is given by
            \begin{equation}
                a_i=\frac{\exp(q_{\mathrm{CLS}}\cdot k_i)}
                {\sum_{j=1}^{N}\exp(q_{\mathrm{CLS}}\cdot k_j)},
                \label{eq:cls_attention_score}
            \end{equation} 
        where $q_{\mathrm{CLS}}$ is the query vector of the \texttt{[CLS]} token and $k_i$ is the key vector of token $x_i$. A larger $a_i$ indicates that token $x_i$ contributes more to the final \texttt{[CLS]} representation.

        Following the task-relevant token selection mechanism in~\cite{luo2025tr}, given a token retention rate $\rho\in(0,1]$, we retain the top $\lfloor\rho N\rfloor$ image tokens according to their attention scores:
            \begin{equation}
                X_{\mathrm{selected}}
                =
                \{x_i\mid i\in\operatorname{arg\,top}_{\lfloor\rho N\rfloor}(a)\},
                \label{eq:selected_tokens}
            \end{equation}
        where $a=[a_1,\ldots,a_N]$. Let $\mathcal I$ denote the index set of unselected tokens. Instead of discarding these tokens, we merge them into one representative token by attention-weighted averaging:
            \begin{equation}
                x_{\mathrm{merged}}
                =
                \frac{\sum_{i\in\mathcal I}a_i x_i}
                {\sum_{i\in\mathcal I}a_i}.
                \label{eq:merged_token}
            \end{equation}
        The refined token sequence after cut-layer token selection is
            \begin{equation}
                X_{\mathrm{refined}}
                =
                \{x_0,X_{\mathrm{selected}},x_{\mathrm{merged}}\}.
                \label{eq:refined_token_sequence}
            \end{equation}
        When $\rho=1$, all image tokens are retained and no merged token is added.

        The intermediate representation $X_{\mathrm{refined}}$ uploaded to the server. The number of uploaded tokens is
            \begin{equation}
                M_\rho
                =
                \begin{cases}
                N+1, & \rho=1,\\
                \lfloor\rho N\rfloor+2, & 0<\rho<1,
                \end{cases}
                \label{eq:compressed_total_token_number}
            \end{equation}
        where the two additional tokens in the case $0<\rho<1$ are the \texttt{[CLS]} token and the merged token. Therefore, $X_{\mathrm{refined}}\in\mathbb R^{M_\rho\times d_e}$.

    \subsection{Delay and Energy Analysis}\label{subsec:delay_energy_analysis}
        In this subsection, We analyze the end-to-end inference delay and energy consumption of the considered collaborative ViT inference system.

        \subsubsection{On-device inference}
            Denote the on-device computational workload of the first $s$ Transformer layers as $N_{\mathrm{FLOP}}(s)$. Since token selection is applied only after the split-layer output is generated, the on-device workload is not reduced by the token retention rate $\rho$. Let $f$ and $c$ denote the clock frequency and the number of FLOPs per cycle of the edge device, respectively. The delay for on-device inference is
                \begin{equation}
                    t^{\mathrm{dev}}(s,f)
                    =
                    \frac{N_{\mathrm{FLOP}}(s)}{fc}.
                    \label{eq:device_delay_system}
                \end{equation}
            Moreover, the corresponding energy consumption is
                \begin{equation}
                    e^{\mathrm{dev}}(s,f)
                    =
                    \eta
                    \frac{N_{\mathrm{FLOP}}(s)}{c}
                    \psi f^2,
                    \label{eq:device_energy_system}
                \end{equation}
            where $\eta$ and $\psi$ represent the power usage effectiveness coefficient and the chip-specific power coefficient of the edge device, respectively.

        \subsubsection{Intermediate token uploading}
            Since the uploaded representation contains $M_\rho$ tokens and each token has embedding dimension $d_e$, the number of transmitted bits is
                \begin{equation}
                    \theta(s,\rho)
                    =
                    M_\rho d_e q,
                    \label{eq:upload_size_system}
                \end{equation}
            where $q$ is the number of quantization bits for each embedding element. Hence, for a given split layer $s$, a smaller token retention rate reduces the intermediate transmission size through the reduced token number $M_\rho$.

        After token selection, the edge device uploads the refined intermediate representation $\mathbf{o}$ to the edge server through the uplink wireless channel. Let $p\in[0,P_{\max}]$ denote the transmit power of the edge device, and let $g$ denote the channel gain between the device and the server. The uplink transmission rate is given by~\cite{tse2005fundamentals}
            \begin{equation}
                r(p)
                =
                B\log_2\left(1+\frac{gp}{B N_0}\right),
                \label{eq:uplink_rate_system}
            \end{equation}
        where $B$ is the uplink bandwidth and $N_0$ is the power spectral density of the additive white Gaussian noise.

        After receiving the uploaded intermediate representation, the edge server executes the remaining $L-s$ Transformer layers to complete the inference task. 

        Using the uplink transmission rate $r(p)$ in \eqref{eq:uplink_rate_system} and the uploaded embedding size $\theta(s,\rho)$ in \eqref{eq:upload_size_system}, the uploading delay is
            \begin{equation}
                t^{\mathrm U}(p,s,\rho)
                =
                \frac{\theta(s,\rho)}{r(p)}.
                \label{eq:upload_delay_system}
            \end{equation}
        The corresponding uploading energy consumption is
            \begin{equation}
                e^{\mathrm U}(p,s,\rho)
                =
                \frac{p\theta(s,\rho)}{r(p)}.
                \label{eq:upload_energy_system}
            \end{equation}

    \subsubsection{On-server inference}
        Denote the original on-server computational workload without token selection as $\widetilde N_{\mathrm{FLOP}}(s)$. Since the computational complexity of a Transformer layer scales with the token number as $12Md_e^2+2M^2d_e$ \cite{haroun2025dhtm}, token selection changes the server-side computational workload. We introduce the token-induced workload scaling factor
            \begin{equation}
                \mu_\rho
                =
                \frac{
                12M_\rho d_e^2+2M_\rho^2d_e
                }{
                12M_0d_e^2+2M_0^2d_e
                }.
                \label{eq:workload_scaling_factor}
            \end{equation}
        After token selection, the on-server workload is approximated by $\mu_\rho\widetilde N_{\mathrm{FLOP}}(s)$. Let $\tilde f$ and $\tilde c$ denote the clock frequency and the number of FLOPs per cycle of the edge server, respectively. The delay for on-server inference is
            \begin{equation}
                t^{\mathrm{srv}}(s,\rho,\tilde f)
                =
                \frac{
                \mu_\rho\widetilde N_{\mathrm{FLOP}}(s)
                }{
                \tilde f\tilde c
                }.
                \label{eq:server_delay_system}
            \end{equation}
        The corresponding energy consumption is
            \begin{equation}
                e^{\mathrm{srv}}(s,\rho,\tilde f)
                =
                \tilde\eta
                \frac{
                \mu_\rho\widetilde N_{\mathrm{FLOP}}(s)
                }{
                \tilde c
                }
                \tilde\psi \tilde f^2,
                \label{eq:server_energy_system}
            \end{equation}
        where $\tilde\eta$ and $\tilde\psi$ denote the power usage effectiveness coefficient and the chip-specific power coefficient of the edge server, respectively. Since the final prediction result is usually small, the downlink feedback delay and energy consumption are neglected\cite{10144680}.

    \subsubsection{Overall delay and energy} 
        The total end-to-end inference delay is the sum of on-device inference delay, intermediate embedding uploading delay, and on-server inference delay:
            \begin{equation}
                T(s,\rho,p,f,\tilde f)
                =t^{\mathrm{dev}}(s,f)+t^{\mathrm U}(p,s,\rho)+t^{\mathrm{srv}}(s,\rho,\tilde f).
                \label{eq:total_delay_system}
            \end{equation}
        Similarly, the total energy consumption is
            \begin{equation}
                E(s,\rho,p,f,\tilde f)=e^{\mathrm{dev}}(s,f) +e^{\mathrm U}(p,s,\rho)+e^{\mathrm{srv}}(s,\rho,\tilde f).
                \label{eq:total_energy_system}
            \end{equation}

\section{Upper Bound Analysis of Inference Distortion Under Token Reduction}\label{sec:distortion_bound}

    This section characterizes the inference distortion induced by selection-based token reduction. We first construct an equal-length representation for measuring the reconstruction distortion at the split layer. We then relate the split-layer perturbation to the server-side output distortion. Finally, motivated by the distortion scaling of $k$-means and vector quantization, we establish a retention-dependent reconstruction-error model and derive a closed-form output distortion bound.

    \subsection{Token Reconstruction Distortion} 
        \label{subsec:token_reconstruction}
        For an input sample $\phi$, let $X_s(\phi)$ denote the token sequence at split layer $s$, as defined in Section~\ref{sec:system_model}. Since the reduced sequence $X_{\mathrm{refined}}(\phi,\rho)$ has a different sequence length from $X_s(\phi)$, the two sequences cannot be directly compared position by position. We therefore construct an equal-length representation $\bar{X}_s(\phi,\rho)=[\bar{x}_0,\ldots,\bar{x}_N]^{\mathsf T}$, where
            \begin{equation}
                \bar{x}_i=\begin{cases}x_i, & i=0 \text{ or } i\notin\mathcal I,\\x_{\mathrm{merged}}, & i\in\mathcal I.\end{cases}
                \label{eq:token_reconstruction}
            \end{equation}

        Here, $\mathcal I$ denotes the index set of discarded tokens, and $x_{\mathrm{merged}}$ is the merged representation defined in Section~\ref{sec:system_model}. The class token and all retained image tokens remain unchanged, whereas each discarded position is replaced by $x_{\mathrm{merged}}$. The reconstructed sequence $\bar{X}_s(\phi,\rho)$ is introduced only for distortion analysis, while the sequence actually transmitted to the server remains $X_{\mathrm{refined}}(\phi,\rho)$.

        The sample-wise squared token reconstruction distortion is measured by
            \begin{equation}
                \left\|X_s(\phi)-\bar{X}_s(\phi,\rho)\right\|_F^2=\sum_{i\in\mathcal I}\left\|x_i-x_{\mathrm{merged}}\right\|_2^2.
                \label{eq:token_reconstruction_distortion}
            \end{equation}
        Equation~\eqref{eq:token_reconstruction_distortion} measures the representation perturbation introduced by the selection-and-merge operation. We define the corresponding mean-squared token reconstruction distortion as
            \begin{equation}
                Q_s(\rho)\triangleq\mathbb E_{\phi\sim\mathcal D}\left[\left\|X_s(\phi)-\bar{X}_s(\phi,\rho)\right\|_F^2\right].
                \label{eq:mean_token_reconstruction_distortion}
            \end{equation}
        When $\rho=1$, no token is discarded, and hence $Q_s(1)=0$.

    \subsection{Approximation of Output Distortion}
        \label{subsec:output_distortion}

        Let $y_s(\phi)$ and $y_s^\rho(\phi)$ denote the output logits obtained without and with token reduction, respectively. The root mean square (RMS) logits distortion is defined as
            \begin{equation}
                D_s(\rho)\triangleq\sqrt{\mathbb E_{\phi\sim\mathcal D}\left[\left\|y_s^\rho(\phi)-y_s(\phi)\right\|_2^2\right]}.
                \label{eq:rms_output_distortion}
            \end{equation}

        Directly characterizing $D_s(\rho)$ is difficult because the server-side sub-model consists of multiple nonlinear Transformer layers \cite{lyu2026larger}. We therefore relate the output perturbation to the reconstruction distortion introduced at the split layer.

        Recent analyses have shown that, although standard dot-product self-attention is not globally Lipschitz over an unbounded input domain, its local sensitivity can be bounded within restricted input regions \cite{castin2024smooth,havens2024local}. Since the considered token representations and retention ratios are restricted to the operating region of the pretrained model, we introduce the following assumption for the server-side sub-model.

        \begin{myAssu}[Local Lipschitz Condition]
             For each split layer $s$, there exists a constant $\ell_s>0$ such that
            \begin{equation}
                \left\|y_s^\rho(\phi)-y_s(\phi)\right\|_2\leq \ell_s\left\|X_s(\phi)-\bar{X}_s(\phi,\rho)\right\|_F
             \label{eq:effective_lipschitz}
            \end{equation}
            for all considered input samples and retention ratios.
            \label{assum1}
        \end{myAssu}

        The coefficient $\ell_s$ characterizes the sensitivity of the server-side sub-model to the perturbation introduced at the split layer. It also incorporates the finite discrepancy between the actual variable-length inference and the equal-length reconstruction used for distortion analysis. Squaring \eqref{eq:effective_lipschitz}, taking the expectation over $\phi$, and using \eqref{eq:rms_output_distortion} and \eqref{eq:mean_token_reconstruction_distortion} yield
            \begin{equation}
                D_s(\rho)\leq \ell_s\sqrt{Q_s(\rho)}.
                \label{eq:output_reconstruction_relation}
            \end{equation}

    \subsection{Retention-Dependent Distortion Bound}
        \label{subsec:retention_bound}
        The reconstruction distortion in \eqref{eq:mean_token_reconstruction_distortion} has the same squared-distance form as the within-cluster distortion minimized by $k$-means. In the considered selection-and-merge operation, each retained token is represented by itself and therefore incurs zero reconstruction error, whereas the discarded tokens are represented by the shared token $x_{\mathrm{merged}}$. Hence, the nonzero reconstruction distortion is the sum of the squared distances between the discarded tokens and their representative. However, the token partition is determined by the attention-based selection rule rather than by minimizing the standard $k$-means objective.

       The $k$-means objective is the empirical form of squared-error vector quantization. For an optimal quantizer with $K$ reconstruction points, classical high-resolution quantization theory shows that, under suitable regularity and moment conditions, the minimum squared distortion satisfies \cite{zador1963quantizing,gersho1992vector,gray1998quantization,graf2000foundations}
        \begin{equation}
            D^\star(K)=\mathcal{O}\left(K^{-2/d}\right),\qquad K\rightarrow\infty,
            \label{eq:high_resolution_scaling}
        \end{equation}
        where $d$ is the source dimension. 
        
        For a sequence of $N$ patch tokens, retaining a fraction $\rho$ yields approximately $\rho N$ retained tokens. Ignoring integer rounding and the additional merged token for this scaling argument, substituting $K\approx\rho N$ into the power-law term gives
        \begin{equation}
            K^{-2/d}\approx(\rho N)^{-2/d} =N^{-2/d}\rho^{-2/d}.
            \label{eq:representative_retention_scaling}
        \end{equation}
        When $N$ is fixed, the factor $N^{-2/d}$ can be absorbed into the scaling coefficient, motivating a power-law dependence on the retention ratio.
        
        Although the considered selection-and-merge operation does not solve the optimal $k$-means problem, its reconstruction error is measured using the same squared-distance criterion. Similar to existing token-merging analysis\cite{liu2026fourier}, we therefore assume that its reconstruction distortion follows a power-law dependence on the available token representatives.
        
        Let the candidate split layers be partitioned into $G$ disjoint groups $\{\mathcal S_g\}_{g=1}^{G}$, and let $g(s)$ denote the group containing split layer $s$. We adopt the following unadjusted scaling:
        \begin{equation}
            Q_s(\rho)=\mathcal{O}\left(\rho^{-\alpha_{g(s)}}\right),
            \label{eq:unadjusted_retention_scaling}
        \end{equation}
        where $\alpha_{g(s)}>0$ is shared by the split layers in the same group. Unlike the exponent $2/d$ in the optimal high-resolution result, $\alpha_{g(s)}$ is not identified with a feature dimension because the token assignments and representatives are constrained by the selection-and-merge rule. Instead, it is estimated from the measured reconstruction distortions.

        The quantity $Q_s(\rho)$ measures the additional reconstruction distortion introduced by token reduction. Since all tokens are retained at $\rho=1$, \eqref{eq:mean_token_reconstruction_distortion} gives $Q_s(1)=0$. The unadjusted power-law term in \eqref{eq:unadjusted_retention_scaling} does not satisfy this boundary condition because $1^{-\alpha_{g(s)}}=1$. We therefore measure the power-law variation relative to the full-token reference:
        \begin{equation}
            \rho^{-\alpha_{g(s)}}-1^{-\alpha_{g(s)}}=\rho^{-\alpha_{g(s)}}-1.
            \label{eq:reference_adjusted_scaling}
        \end{equation}

        Accordingly, we adopt the following assumption for the finite retention-ratio range considered in this work.

        \begin{myAssu} 
            For each split layer $s$, there exists a layer-dependent constant $\beta_s>0$ such that
            \begin{equation}
                Q_s(\rho)\leq \beta_s^2\left(\rho^{-\alpha_{g(s)}}-1\right),
                \label{eq:retention_distortion_scaling}
            \end{equation}
            where $\rho\in[\rho_{\min},1]$.
             \label{assum2}
        \end{myAssu}
        
        Here, $\beta_s$ captures the layer-dependent scale of the reconstruction distortion, whereas $\alpha_{g(s)}$ determines the common power-law variation shared by the split layers in group $g(s)$. Both parameters are calibrated from measured reconstruction distortions. The subtraction term makes the model consistent with the full-token condition $Q_s(1)=0$ and is not part of the classical high-resolution quantization result. Combining Assumptions \ref{assum1} and \ref{assum2} gives the following result.

        \begin{theorem}\label{theorem1}
            Under Assumptions~1 and~2, the inference distortion induced by selection-based token reduction satisfies
            \begin{equation}
            D_s(\rho)\leq \gamma_s\sqrt{\rho^{-\alpha_{g(s)}}-1},\qquad \rho\in[\rho_{\min},1],
            \label{eq:closed_form_distortion_bound}
            \end{equation}
            where $\gamma_s=\ell_s\beta_s$.
        \end{theorem}

        \begin{myPro}
            Substituting \eqref{eq:retention_distortion_scaling} into \eqref{eq:output_reconstruction_relation} using $\gamma_s=\ell_s\beta_s$ completes the proof. 
        \end{myPro}

        Theorem \ref{theorem1} provides a closed-form upper bound on the inference distortion. For each candidate split layer, the bound is determined by the layer-dependent coefficient $\gamma_s$ and the group-dependent exponent $\alpha_{g(s)}$. The right-hand side of \eqref{eq:closed_form_distortion_bound} is used as the distortion objective in the subsequent joint optimization problem.

\section{Distortion-Aware Joint Optimization}
    \label{sec:optimization}

    \subsection{Problem Formulation}
    \label{subsec:problem_formulation}

        We jointly optimize the split point $s$, token retention ratio $\rho$, transmit power $p$, and computation frequencies $f$ and $\tilde f$ to minimize the inference distortion bound under latency, energy, and hardware constraints. Based on Theorem~1, the objective is defined as
            \begin{equation}
                \overline D_s(\rho)
                =
                \gamma_s\sqrt{\rho^{-\alpha_{g(s)}}-1}.
                \label{eq:optimization_distortion_bound}
            \end{equation}
        Accordingly, the joint optimization problem is formulated as
            \begin{subequations}
                \begin{align}
                \text{(P1)}:\quad
                \min_{s,\rho,p,f,\tilde f}\quad
                &\overline D_s(\rho)
                \label{eq:p1_objective}\\
                \mathrm{s.t.}\quad
                &T(s,\rho,p,f,\tilde f)\leq T_{\max},
                \label{eq:p1_delay}\\
                &E(s,\rho,p,f,\tilde f)\leq E_{\max},
                \label{eq:p1_energy}\\
                &s\in\{1,\ldots,L-1\},
                \label{eq:p1_split}\\
                &\rho_{\min}\leq\rho\leq1,
                \label{eq:p1_rho}\\
                &0\leq p\leq P_{\max},
                \label{eq:p1_power}\\
                &0<f\leq f_{\max},\quad
                0<\tilde f\leq\tilde f_{\max}.
                \label{eq:p1_freq}
                \end{align}
            \end{subequations}
        Constraints \eqref{eq:p1_delay} and \eqref{eq:p1_energy} require the total inference delay and energy consumption to remain within the prescribed budgets $T_{\max}$ and $E_{\max}$, respectively. Constraints \eqref{eq:p1_split}--\eqref{eq:p1_freq} specify the admissible split points, retention ratios, and communication and computation resources. A larger retention ratio reduces the distortion bound but may increase the uplink payload and server-side workload. The achievable retention ratio therefore depends on both the split point and resource allocation.

        Problem~(P1) is a mixed-integer nonlinear programming (MINLP) problem, where the discrete split-point decision and the coupling among the remaining variables through the resource constraints render the problem NP-hard. Its objective, however, depends only on $s$ and $\rho$, while the resource variables determine whether a given pair $(s,\rho)$ is feasible. This structure enables a nested solution procedure for each candidate split point, where an outer search optimizes the token retention ratio by invoking an inner resource allocation subproblem to assess feasibility under the latency and energy constraints. The joint solution is then obtained by selecting the split point and its associated configuration that achieve the smallest distortion bound.

    \subsection{Proposed Solution}
        \label{subsec:proposed_solution}
        We solve Problem~(P1) by enumerating the candidate split points. For each fixed split point \(s\), we first exploit the monotonic relationship between the distortion bound and the retention ratio to simplify the optimization problem. Specifically, since \(s\) is fixed, the parameters \(\gamma_s\) and \(\alpha_{g(s)}\) are constants, and
        \begin{equation}
            \frac{\partial\overline D_s(\rho)}{\partial\rho}
            =
            -\frac{\gamma_s\alpha_{g(s)}\rho^{-\alpha_{g(s)}-1}}
            {2\sqrt{\rho^{-\alpha_{g(s)}}-1}}
            <0,
            \label{eq:distortion_monotonicity}
        \end{equation}
        for \(\rho\in[\rho_{\min},1)\). Therefore, \(\overline D_s(\rho)\) is monotonically decreasing with respect to \(\rho\). 
        
        Consequently, for a given split point, minimizing the distortion bound is equivalent to maximizing the retention ratio subject to the latency, energy, and resource constraints. Problem~(P1) can thus be reduced to (P2):
        \begin{subequations}
            \begin{align}
            \text{(P2)}: &\quad
           \max_{\rho,p,f,\tilde f}\quad
            \rho
            \label{eq:p2_objective}\\
            \mathrm{s.t.}\quad&
            T(s,\rho,p,f,\tilde f)\leq T_{\max},
            \label{eq:p2_delay}\\
            &E(s,\rho,p,f,\tilde f)\leq E_{\max},
            \label{eq:p2_energy}\\
            &\rho_{\min}\leq\rho\leq1,
            \label{eq:p2_rho}\\
            &0\leq p\leq P_{\max},
            \label{eq:p2_power}\\
            &0<f\leq f_{\max},
            \label{eq:p2_freq1}\\
            &0<\tilde f\leq\tilde f_{\max}.
            \label{eq:p2_freq2}
            \end{align}
        \end{subequations}
        
        After solving Problem~(P2) for each candidate split point, the split point yielding the minimum distortion bound is selected as the final solution.For a given pair $(s,\rho)$, feasibility requires a resource allocation satisfying both the latency and energy constraints. Let $E_{\min}(s,\rho)$ denote the minimum energy consumption achievable under the latency and hardware constraints. The pair is feasible if and only if this minimum does not exceed $E_{\max}$. Hence, evaluating $E_{\min}(s,\rho)$ provides the feasibility test required for the retention-ratio search.

        To obtain $E_{\min}(s,\rho)$, we replace the transmit power by the uplink transmission time $\tau$. From the uplink-rate model, the corresponding transmit power is
        \begin{equation}
            p
            =
            \frac{BN_0}{g}
            \left(2^{\frac{\theta(s,\rho)}{B\tau}}-1\right).
            \label{eq:power_from_upload_time}
            \end{equation}
            The uploading energy is then expressed as
            \begin{equation}
            e^{\mathrm U}(\tau,s,\rho)
            =
            \tau\frac{BN_0}{g}
            \left(2^{\frac{\theta(s,\rho)}{B\tau}}-1\right),
            \label{eq:upload_energy_tau}
        \end{equation}
        while the maximum transmit-power constraint becomes
        \begin{equation}
            \tau\geq\frac{\theta(s,\rho)}{r(P_{\max})}.
            \label{eq:tau_lower_bound}
        \end{equation}
        The minimum energy consumption is therefore obtained from
        \begin{subequations}
            \begin{align}
            \text{(P3)}: \quad 
            \min_{\tau,f,\tilde f}  & \quad   e^{\mathrm{dev}}(s,f)+e^{\mathrm U}(\tau,s,\rho)+e^{\mathrm{srv}}(s,\rho,\tilde f)\\
            \mathrm{s.t.}\quad
            &t^{\mathrm{dev}}(s,f)+\tau+t^{\mathrm{srv}}(s,\rho,\tilde f)\leq T_{\max},\\
            &\tau\geq\frac{\theta(s,\rho)}{r(P_{\max})},\\
            &0<f\leq f_{\max},\quad \\
            &0<\tilde f\leq\tilde f_{\max}.
            \end{align}
        \end{subequations}
        
      For fixed $(s,\rho)$, the convexity of Problem~(P3) is established in the following theorem.

        \begin{theorem}
        \label{thm:p3_convexity}
        For any fixed split point $s$ and token retention ratio $\rho$, Problem~(P3) is convex with respect to $(\tau,f,\tilde f)$.
        \end{theorem}
        
        \begin{proof}
        For fixed $(s,\rho)$, the computation-energy terms are convex quadratic functions of the frequencies. The uploading-energy term is a positive multiple of $\tau(2^{a/\tau}-1)$, where $a=\theta(s,\rho)/B$ is constant, and is convex by the perspective property of $2^x-1$. Hence, the objective is jointly convex. The latency constraint is convex since the computation delays are convex reciprocal functions of positive frequencies and the uploading delay is affine in $\tau$. All remaining constraints are affine. Therefore, Problem~(P3) is convex.
        \end{proof}

        By Theorem~\ref{thm:p3_convexity}, Problem~(P3) can be solved using standard convex optimization methods.Let $E_{\min}(s,\rho)$ denote the optimal value of Problem~(P3). If Problem~(P3) is infeasible, we define $E_{\min}(s,\rho)=+\infty$. The pair $(s,\rho)$ is feasible if and only if
        \begin{equation}
            E_{\min}(s,\rho)\leq E_{\max}.
            \label{eq:energy_feasibility}
        \end{equation}
        
        For a fixed split point $s$, consider two retention ratios $\rho_1\leq\rho_2$. The token-number model gives $M_{\rho_1}\leq M_{\rho_2}$, implying that both the uplink payload and server-side workload are nondecreasing in $\rho$. Under the same transmit power and computation frequencies, reducing the retention ratio therefore does not increase the total delay or energy consumption, while the resource bounds remain unchanged. Consequently, any resource allocation feasible at $\rho_2$ is also feasible at $\rho_1$. This monotonic feasibility property permits a bisection search based on \eqref{eq:energy_feasibility}.

        For each split point, infeasibility at $\rho_{\min}$ excludes that split point, whereas feasibility at $\rho=1$ yields full-token inference. Otherwise, bisection is initialized with the feasible lower endpoint $\rho_{\min}$ and the infeasible upper endpoint $1$. At each iteration, Problem~(P3) is solved at the midpoint, which replaces the lower endpoint if feasible and the upper endpoint otherwise. The search terminates when the interval width falls below a prescribed tolerance. The returned feasible lower endpoint, denoted by $\rho_s^\star$, approximates the supremum of the feasible retention ratios within that tolerance.

        Finally, let $\mathcal S_{\mathrm F}$ denote the set of feasible split points. Since the distortion parameters depend on $s$, the final solution is selected according to the achieved distortion bound rather than the retention ratio:
        \begin{equation}
            s^\star
            \in
            \arg\min_{s\in\mathcal S_{\mathrm F}}
            \overline D_s(\rho_s^\star),
            \qquad
            \rho^\star=\rho_{s^\star}^\star.
            \label{eq:optimal_split_and_retention}
        \end{equation}
        The corresponding computation frequencies and uploading time are obtained from Problem~(P3) at $(s^\star,\rho^\star)$, and the transmit power is recovered from \eqref{eq:power_from_upload_time}. If no split point is feasible, Problem~(P1) is infeasible under the prescribed latency and energy budgets.The overall solution procedure is summarized in Algorithm~\ref{alg:joint_optimization}.

        \begin{algorithm}[t]
        \caption{Joint Optimization of Model Partitioning, Token Retention, and Resource Allocation}
        \label{alg:joint_optimization}
        \begin{algorithmic}[1]
        \REQUIRE System and distortion parameters, $T_{\max}$, $E_{\max}$, $\rho_{\min}$, and tolerance $\epsilon$.
        \ENSURE $(s^\star,\rho^\star,p^\star,f^\star,\tilde f^\star)$ or infeasibility.
        \STATE Initialize $\mathcal S_{\mathrm F}\gets\emptyset$.
        \FOR{$s=1,\ldots,L-1$}
            \STATE Solve (P3) at $\rho_{\min}$ to obtain $E_{\min}(s,\rho_{\min})$.
            \IF{$E_{\min}(s,\rho_{\min})\leq E_{\max}$}
                \STATE $\mathcal S_{\mathrm F}\gets\mathcal S_{\mathrm F}\cup\{s\}$.
                \STATE Solve (P3) at $\rho=1$.
                \IF{$E_{\min}(s,1)\leq E_{\max}$}
                    \STATE $\rho_s^\star\gets1$.
                \ELSE
                    \STATE Obtain $\rho_s^\star$ by outer bisection on $[\rho_{\min},1]$ with tolerance $\epsilon$, solving inner problem (P3) at each trial ratio to test \eqref{eq:energy_feasibility}.
                \ENDIF
            \ENDIF
        \ENDFOR
        \IF{$\mathcal S_{\mathrm F}=\emptyset$}
            \STATE Report infeasibility.
        \ELSE
            \STATE Select $(s^\star,\rho^\star)$ using \eqref{eq:optimal_split_and_retention}.
            \STATE Obtain $(\tau^\star,f^\star,\tilde f^\star)$ by solving (P3) at $(s^\star,\rho^\star)$.
            \STATE Recover $p^\star$ using \eqref{eq:power_from_upload_time}.
        \ENDIF
        \end{algorithmic}
        \end{algorithm}

        \begin{figure}[t]
        	\centering
        	\includegraphics[width=\columnwidth]{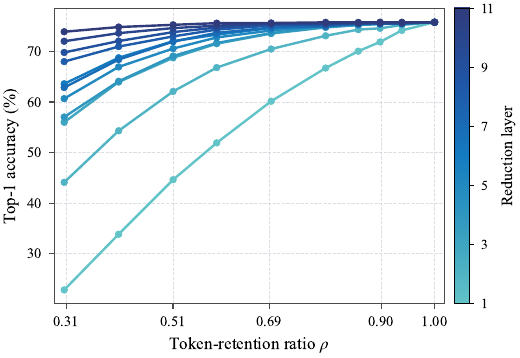}
        	\caption{Top-1 accuracy versus token-retention ratio at different token reduction layers.}
        	\label{fig:accuracy_retention_layers}
        \end{figure}   
        
    \section{Performance Evaluation}
    \label{sec:experiments}
        In this section, we  evaluate the proposed joint token reduction and resource allocation design for collaborative ViT inference. The experiments are implemented in PyTorch and conducted on an NVIDIA GeForce RTX 3060 GPU.

        \subsection{Experimental Setup}
        \label{subsec:experimental_setup}
        \textbf{Model and datasets}: We conduct experiments on CIFAR-100~\cite{krizhevsky2009learning} and ImageNet-1K~\cite{russakovsky2015imagenet} using ViT-Small/32~\cite{vit} with 12 Transformer blocks. At the input resolution of $224\times224$, each image is represented by $49$ patch tokens and one classification token. Accuracy is evaluated on held-out validation data from both datasets. The model achieves Top-1 accuracies of $89.52\%$ and $75.79\%$ on CIFAR-100 and ImageNet-1K, respectively. Token reduction is directly applied to the trained models without additional retraining or fine-tuning.

        \textbf{System settings:} Unless otherwise specified, we adopt system parameters consistent with the collaborative edge-inference setting in~\cite{lyu2026larger}. The maximum clock frequencies of the edge device and server are set to $f_{\max}=1$~GHz and $\tilde f_{\max}=4$~GHz, with computation efficiencies of $c=32$ and $\tilde c=128$ FLOPs per cycle. The uplink follows block Rayleigh fading with an average channel power gain of $10^{-5}$. We generate 300 independent channel realizations and use the same realizations for all compared methods. The bandwidth, maximum transmit power, and noise power spectral density are set to $B=5$~MHz, $P_{\max}=0.5$~W, and $N_0=2\times10^{-19}$~W/Hz, respectively. The device and server PUE coefficients are $(\eta,\tilde\eta)=(1,2)$, and their chip-specific power coefficients are $(\psi,\tilde\psi)=(5\times10^{-29},1\times10^{-28})$. The reported results are averaged over the channel realizations, while the latency and energy limits are varied as shown in the corresponding experiments.

        \textbf{Baselines:} We compare the proposed design with the following baselines. 1) \emph{Fixed Split}: The model is partitioned at $s=4$, while the token retention ratio and communication/computation resources are optimized subject to the system constraints. 2) \emph{Fixed Retention}: The number of retained patch tokens is fixed at $k=34$ for CIFAR-100 and $k=32$ for ImageNet-1K, while the split point and resource variables are optimized. 3) \emph{Janus}: Following~\cite{jiang2025janus}, progressive token reduction is applied across Transformer layers, and the pruning level and split point are selected according to the network and resource conditions. 4) \emph{No Reduction}: The complete token sequence is retained throughout inference, providing the reference accuracy without token reduction.

        \begin{figure}[t]
        	\centering
        	\includegraphics[width=\columnwidth]{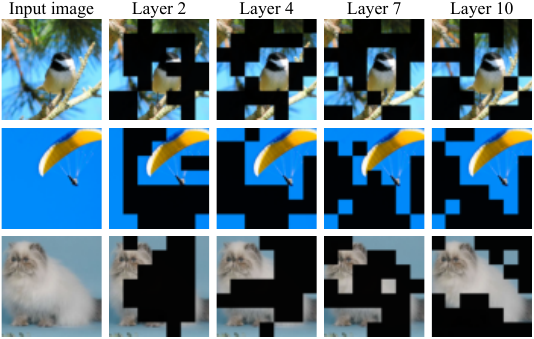}
        	\caption{Visualization of retained patch tokens at different Transformer layers with $k=24$ retained patches, corresponding to $\rho=24/49\approx0.49$. Darkened patches are represented through the merged token.}
        	\label{fig:token_visualization}
        \end{figure}

    \subsection{Validation of Distortion Approximation}
    \label{subsec:distortion_validation}
        We first examine how token retention affects inference accuracy across different candidate split layers. As shown in Fig.~\ref{fig:accuracy_retention_layers}, accuracy generally increases with the retention ratio $\rho$, but the sensitivity varies considerably across layers. Token reduction at shallow layers causes a substantially larger accuracy drop, because early-layer representations have not yet formed sufficiently stable semantic structures. In contrast, deeper-layer representations are more robust to moderate token reduction. This layer-dependent behavior confirms that the retention ratio and split point should be jointly selected rather than optimized independently.
    
        Figure~\ref{fig:token_visualization} provides a qualitative view of the proposed token reduction mechanism. Although the retained patches vary across layers, they consistently cover discriminative object regions, while information from the remaining patches is represented by the merged token. This behavior illustrates how attention-guided selection and token merging preserve task-relevant visual information instead of simply discarding low-ranked patches.

        We next validate the retention-dependent distortion approximation using three representative split points, namely $s=3$, $s=6$, and $s=11$, corresponding to the shallow, middle, and deep portions of the ViT backbone. 

\begin{figure*}[t]
            \centering
            \includegraphics[width=\textwidth]{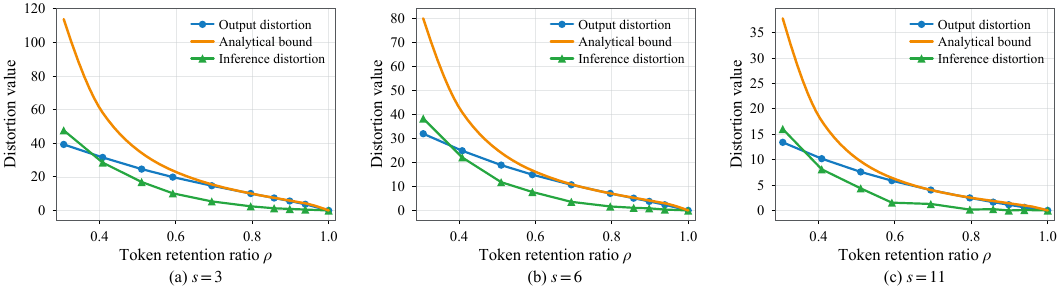}
            \caption{Validation of the retention-dependent distortion approximation at representative split points $s=3$, $6$, and $11$. The analytical bound captures the retention-dependent trend of the measured output distortion and reflects the different sensitivities of shallow, middle, and deep split points.}
            \label{fig:distortion_validation}
        \end{figure*}

        Fig.~\ref{fig:distortion_validation} illustrates the relationships among the analytical distortion bound, measured output distortion, and inference-result distortion under different token retention ratios at representative split points $s=3$, $6$, and $11$. As the retention ratio $\rho$ increases, all three distortion measures decrease consistently and approach zero when the complete token sequence is retained. The analytical bound captures both the monotonic decay with respect to $\rho$ and the layer-dependent sensitivity to token reduction. In particular, token reduction at the shallow split point $s=3$ introduces substantially larger distortion, whereas the deeper split point $s=11$ is considerably more robust over the same retention-ratio range. Moreover, the gap between the analytical bound and the measured output distortion generally narrows in the moderate-to-high retention region, which constitutes the principal operating range of the proposed system. The inference-result distortion also follows a consistent decreasing trend, indicating that the output distortion provides a meaningful characterization of the degradation in the final inference result. These observations support the use of the derived analytical bound as a tractable surrogate for comparing candidate split-point and token-retention configurations in the subsequent joint optimization.

         \begin{figure}[t]
            \centering
            \includegraphics[width=\columnwidth]{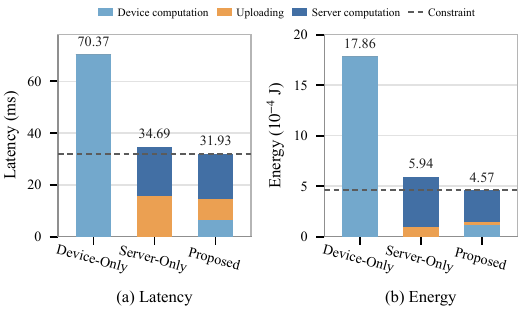}
            \caption{Latency and energy breakdown of different inference modes
            on ImageNet-1K at the matched Top-1 accuracy of $75.79\%$:
            (a) end-to-end latency under the energy constraint
            $E_{\max}=4.6\times10^{-4}$ J and
            (b) total energy consumption under the latency requirement
            $T_{\max}=32$ ms. 
            }
            \label{fig:resource_breakdown}
        \end{figure}
        
        \begin{figure}[t]
            \centering
            \includegraphics[width=\columnwidth]{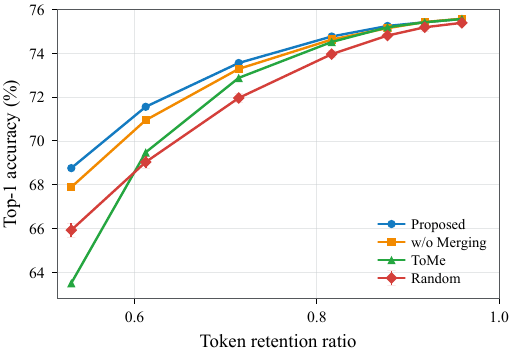}
            \caption{Top-1 accuracy of different token reduction strategies at split point $s=3$. 
            }
            \label{fig:token_method_comparison}
        \end{figure}

    \subsection{Performance of the Proposed Design}
        \label{subsec:performance}
        \textbf{Comparison of inference deployment modes:} We first compare device-only, server-only, and collaborative inference to examine the effects of model partitioning and resource allocation on latency and energy consumption. All three execution modes retain the complete token sequence, i.e., $\rho=1$, and achieve an ImageNet-1K Top-1 accuracy of $75.79\%$. Fig.~\ref{fig:resource_breakdown} decomposes their latency and energy consumption into device computation, uplink transmission, and server computation. This comparison evaluates the resource consumption of different deployment modes without introducing token-reduction distortion.
    
        As shown in Fig.~\ref{fig:resource_breakdown}(a), collaborative inference achieves an end-to-end latency of $31.93$ ms, compared with $34.69$ ms for server-only inference and $70.37$ ms for device-only inference. Device-only inference incurs substantial computation latency because the entire model is executed on the resource-constrained device. Server-only inference benefits from the server's stronger computation capability but requires uploading the input data before inference. By selecting an appropriate split point and allocating communication and computation resources, collaborative inference distributes the workload between the device and server and achieves lower end-to-end latency.
        
        Fig.~\ref{fig:resource_breakdown}(b) presents the corresponding energy breakdown. Device-only inference consumes $17.86\times10^{-4}$ J, while server-only inference consumes $5.94\times10^{-4}$ J through uplink transmission and server-side computation. Collaborative inference reduces the total energy consumption to $4.57\times10^{-4}$ J. These results demonstrate that model partitioning and resource allocation can jointly reduce latency and energy consumption while maintaining the same inference accuracy.
        
        Nevertheless, full-token collaborative inference still requires transmitting the complete intermediate sequence and processing it through the remaining server-side Transformer layers. These costs limit the extent to which model partitioning and resource allocation alone can accommodate tighter latency and energy constraints. When full-token inference cannot satisfy the prescribed budgets, incorporating token reduction can further reduce the transmitted data volume and server-side computation workload, while potentially introducing inference quality loss. This motivates the joint design of token retention, model partitioning, and resource allocation to meet the system constraints while preserving inference quality. We next evaluate the proposed selection-and-merging mechanism before examining the performance of the complete joint design under varying latency and energy budgets.
        
        \textbf{Comparison of token reduction strategies:} To evaluate the proposed selection-and-merging mechanism independently of resource allocation, we consider the following variants and baselines: 1) \emph{w/o Merging}: An ablated variant that retains tokens with the highest class-attention scores, while directly discarding the remaining tokens without merging them. 2) \emph{ToMe}: Tokens are merged according to their feature similarity using the merging procedure of ToMe~\cite{tome}, applied only at the selected split layer. 3) \emph{Random}: Patch tokens are retained randomly without using their attention scores or feature similarity.

        Fig.~\ref{fig:token_method_comparison} compares the proposed selection-and-merging method with w/o Merging, ToMe, and Random at the shallow split point $s=3$. All methods use the same pretrained backbone and are evaluated at identical token retention ratios. The proposed method consistently outperforms w/o Merging and Random across the evaluated range. At the lowest retention ratio, it improves Top-1 accuracy by approximately $0.87$ and $2.83$ percentage points over w/o Merging and Random, respectively. The advantage is particularly evident at low retention ratios, where directly discarding tokens results in considerable information loss. Compared with ToMe, the proposed method achieves a substantially higher accuracy in this regime, with an improvement of approximately $5.25$ percentage points at the lowest evaluated retention ratio. As the retention ratio increases, the differences among the structured reduction methods gradually decrease because less information is removed.
        
        These results demonstrate the advantage of combining attention-guided token selection with residual-information aggregation. The w/o Merging variant preserves tokens with high class-attention scores but completely discards the remaining tokens, whereas Random does not account for their unequal contributions to classification. ToMe preserves information through similarity-based merging but does not explicitly prioritize tokens according to their relevance to the classification result. By retaining task-relevant tokens and aggregating the remaining information into a representative token, the proposed method provides greater robustness to aggressive token reduction at the shallow split point, which is particularly important for reducing transmission and server-side computation in collaborative inference.

        \begin{figure*}[t]
            \centering
            \includegraphics[width=\textwidth]{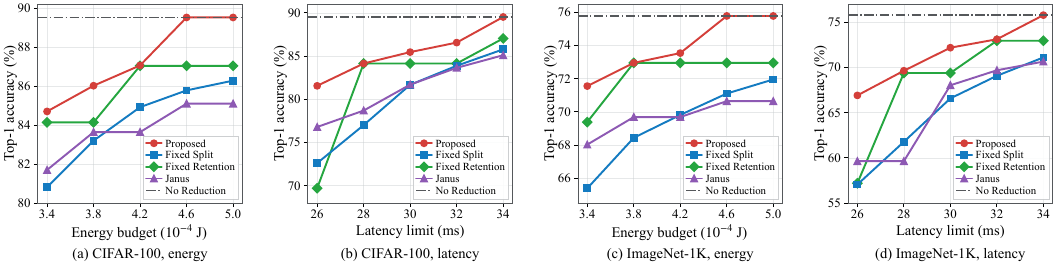}
            \caption{Top-1 accuracy under different energy and latency constraints: (a) CIFAR-100 under varying energy budgets, (b) CIFAR-100 under varying latency requirements, (c) ImageNet-1K under varying energy budgets, and (d) ImageNet-1K under varying latency requirements. The dash-dotted line denotes the accuracy without token reduction.}
            \label{fig:system_performance}
        \end{figure*}
        
        \textbf{Performance under energy and latency constraints:} Fig.~\ref{fig:system_performance} presents the Top-1 accuracy achieved by different schemes under varying energy and latency constraints on CIFAR-100 and ImageNet-1K. As shown in Figs.~\ref{fig:system_performance}(a) and \ref{fig:system_performance}(c), the inference accuracy generally improves as the energy budget increases, since a relaxed energy constraint allows the system to retain more informative tokens and allocate additional communication and computation resources. The proposed design achieves the highest accuracy over the evaluated energy range and gradually approaches the no-reduction accuracy on both datasets. In contrast, Fixed Retention exhibits clear performance plateaus because its predetermined token-retention level prevents it from exploiting additional energy to preserve more tokens. Although Fixed Split can adjust the token-retention ratio, its fixed partition restricts the available trade-off among device computation, feature transmission, and server computation. Janus also improves with the energy budget, but remains below the proposed design because its progressive reduction policy does not jointly adapt the single reduction position, retention ratio, and communication and computation resources to the considered constraints.

        A similar trend can be observed under varying latency requirements in Figs.~\ref{fig:system_performance}(b) and \ref{fig:system_performance}(d). Under stringent latency constraints, the proposed method provides a particularly clear advantage because it can jointly select the split point and token-retention ratio to reduce both the transmitted intermediate representation and the server-side token-processing workload. As the latency requirement is relaxed, more tokens can be retained and the accuracy of all schemes generally increases. Nevertheless, Fixed Retention reaches a plateau once its fixed token configuration becomes the limiting factor, while Fixed Split cannot benefit from adapting the partition to the changing latency budget. The proposed design continues to improve and reaches the no-reduction accuracy at the largest evaluated latency requirement on both datasets. The piecewise-constant segments and discrete accuracy increases in the curves arise from the discrete choices of split point and retained-token number. Overall, these results demonstrate that the observed performance gain results from jointly coordinating token reduction, model partitioning, wireless transmission, and heterogeneous computation resources rather than optimizing any individual component alone.

    \section{Conclusion}\label{sec:conclusion}
        In this work, we developed a distortion-aware device-edge collaborative inference framework for Vision Transformers over resource-constrained wireless edge networks. The proposed method retains task-relevant tokens based on class-attention scores and merges the remaining tokens into a representative token to reduce transmission and computation overhead. We established the relationship between split-layer token reconstruction distortion and model output distortion, and derived a closed-form bound that captures the effects of the token retention ratio and split point. Based on this bound, we jointly optimized the split point, retention ratio, transmit power, and device/server computation frequencies under latency, energy, power, and computation constraints. Experiments showed that the analytical bound captures the distortion trends across different retention ratios and split points, while the proposed token selection-and-merging method performs particularly well under shallow splits and low retention ratios. Evaluations on CIFAR-100 and ImageNet-1K further demonstrated favorable accuracy-latency-energy trade-offs over Fixed Split, Fixed Retention, and Janus. These results highlight the importance of jointly designing token reduction, model partitioning, and resource allocation.

        Several directions could be explored in future work. In multi-device and multi-server scenarios, device-server association and inference scheduling can be incorporated into the joint design to account for resource contention and queueing delays. Analyzing distortion accumulation across multiple token reduction layers would support the optimization of layer-specific retention ratios. For object detection and semantic segmentation, spatially aware selection and merging strategies can be developed alongside task-specific distortion measures to balance prediction quality and resource consumption.

\bibliographystyle{IEEEtran}
\bibliography{main}

\end{document}